# Angular Interplay between Superconducting Ordering and Nonreciprocity Revealed by Angle-Resolved Spectroscopy in Nickelates

Minyi Xu[1,2†], Junlong Wu[1†], Yitian Guo[2], Xiaofang Fu[1], Ke Zhang[1], Huaqian Leng[1], Peng Li[2], Guangming Zhang[3,4], Jiangping Hu[5,6] and Liang Qiao[1,2*]

[1]School of Physics, University of Electronic Science and Technology of China, Chengdu 611731, China.

[2]State Key Laboratory of Electronic Thin Films and Integrated Devices, University of Electronic Science and Technology of China, Chengdu 611731, China.

[3]State Key Laboratory of Low Dimensional Quantum Physics, Department of Physics, Tsinghua University, Beijing 100084, China;

[4]School of Physical Science and Technology, ShanghaiTech University, Shanghai 201210, China;

[5]Beijing National Laboratory for Condensed Matter Physics and Institute of Physics, Chinese Academy of Sciences, Beijing 100049, China;

[6]School of Physical Sciences, University of Chinese Academy of Sciences, Beijing 100190, China.

†These authors contributed equally to this work.

*Contact author: liang.qiao@uestc.edu.cn

## ABSTRACT

Superconducting nonreciprocity offers a promising route to interrogate spontaneous symmetry breaking and develop cryogenic electronics. Despite extensive effort into its origins, a unified picture of how phase coherence and Cooper pairing, the two essential ingredients of superconductivity, shape nonreciprocal transport remains elusive. Infinite-layer nickelates offer a compelling high-$T_c$ platform for addressing this question, but microfabrication and measurement challenges hamper studies of their intrinsic nonreciprocity. Here we report zero-field superconducting nonreciprocity in capping-free $Sm_{0.95-x}Ca_{0.05}Eu_xNiO_2$ microdevices and show how phase coherence and pairing robustness selectively shape its angular structure. Using continuous angle-resolved nonreciprocal spectroscopy, we map superconducting rectification across in-plane current direction and amplitude, resolving two anisotropic nonreciprocal windows with twofold low-current and fourfold high-current envelopes. These envelopes track the anisotropies of phase stiffness and pairing robustness, respectively, establishing a direct correspondence between superconducting nonreciprocity, phase coherence, and pairing amplitude. Programming the current vector further selects the nonreciprocal polarity and operating window, enabling reconfigurable field-free superconducting rectification. Our findings support an order-parameter framework that organizes diverse mechanisms of superconducting nonreciprocity around phase coherence, pairing, and their coupling.

# I. INTRODUCTION

Nonreciprocal superconductivity, manifested as inequivalent transport upon current reversal below the superconducting transition temperature $T_c$, offers opportunities in quantum electronics and exotic physics [1]. Such nonreciprocity in critical current gives rise to the superconducting diode effect (SDE) [2, 3], whereby transport remains dissipationless in one direction but becomes resistive in the opposite, offering a crucial building block for cryogenic circuits [4, 5]. Moreover, intrinsic nonreciprocity can provide insight into spontaneous time-reversal symmetry breaking [6], finite-momentum pairing [7, 8], and chiral edge states [9], imposing strict constraints on the superconducting pairing mechanism. Nevertheless, despite its observation across diverse systems, how nonreciprocity emerges from the superconducting ordering remains a fundamental open question.

Experimental and theoretical studies have linked superconducting nonreciprocity to distinct processes governing superconducting stability and transport [10–13]. Finite-momentum pairing has been proposed to produce unequal critical currents through asymmetric free-energy landscapes [7, 8, 14]. Josephson-inductance measurements connect nonreciprocal supercurrents to an asymmetric current–phase relation [11], while vortex dynamics can generate nonreciprocal dissipation without destroying local pairing [15, 16] (Fig. 1(a)). These processes involve different aspects of superconducting order, sustained by the coupled ingredients of Cooper pairing and macroscopic phase coherence. However, a unified picture of how phase coherence and pairing robustness shape nonreciprocity within the same superconducting state remains elusive (Fig. 1(b)) [17]. Establishing such a framework is experimentally challenging because different mechanisms can produce similar nonreciprocal signatures that conventional measurements cannot readily distinguish. Symmetry provides a distinct perspective for disentangling these contributions [18]. Angle-resolved quasiparticle spectroscopy and thermodynamic measurements resolve nodal structures and nematicity associated with pairing [19 – 21], whereas phase-stiffness measurements distinguish preferred directions of macroscopic phase coherence [22]. Angular nonreciprocity measurements likewise constrain the symmetry and orientation of candidate symmetry-breaking orders [23 – 25]. A key question is how to establish these correspondences experimentally, given the challenge of jointly resolving angle-resolved nonreciprocity, phase coherence and pairing within the same device.

Infinite-layer nickelates, as an emerging family of high-temperature superconductors beyond the cuprates, offer a compelling platform for addressing these issues [22, 26 – 32]. Although sharing the same square-planar $d^9$ motif as cuprates, nickelates show important distinctions, particularly in multiband electronic structure and self-doping characteristics [32]. Recently, superconductivity with $T_c$ approaching 40 K at ambient pressure was reported in $Sm_{1-x-y-z}Eu_xCa_ySr_zNiO_2$ thin films [26]. Despite this progress, whether infinite-layer nickelates host intrinsic zero-field superconducting nonreciprocity, and how such nonlinearity couples to superconductivity, remains unexplored.

To answer these questions, we introduce continuous angle-resolved nonreciprocal spectroscopy in $Sm_{0.95-x}Ca_{0.05}Eu_xNiO_2$ microdevices using a cryogenic, capping-free microfabrication. We uncover intrinsic zero-field rectification in two nonreciprocal windows whose twofold and fourfold angular envelopes track phase stiffness and depairing strength, respectively. These correspondences show how distinct superconducting degrees of freedom shape nonlinearity in infinite-layer nickelates. Vector-current control further selects the rectification polarity and operating window, enabling reconfigurable field-free operation. Our results establish an angular correlation between superconducting ordering and zero-field nonreciprocity, highlighting infinite-layer nickelates as a high-$T_c$ platform for zero-field nonreciprocal transport and programmable cryogenic electronics.

# II. RESULTS

## A. Zero-field superconducting nonreciprocity

A prerequisite for using superconducting nonreciprocity as a probe of the condensate is to distinguish intrinsic nonlinear transport from fabrication-induced symmetry breaking [33, 34]. This is particularly challenging in infinite-layer nickelates, whose synthesis requires balancing oxygen removal against structural degradation [35]. Subsequent nanofabrication must preserve superconductivity through thermal and chemical processing, despite documented sensitivity to heating, water and solvent exposure [36]. $SrTiO_3$ capping layers help stabilize the infinite-layer phase [26, 35, 37], but introduce additional interfaces that can modify its electronic and magnetic properties [38, 39], complicating the identification of intrinsic nonreciprocity. The central challenge is therefore to preserve robust superconductivity throughout nanofabrication without $SrTiO_3$ capping.

To address these competing requirements, we developed a cryogenic, capping-free nanofabrication method that maximally preserves superconductivity in metastable infinite-layer nickelates by minimizing thermal, chemical and ambient exposure. The ~10-nm-thick $Sm_{0.95-x}Ca_{0.05}Eu_xNiO_2$ films were epitaxially grown on $(LaAlO_3)_{0.3}(SrAl_{0.5}Ta_{0.5}O_3)_{0.7}$ substrates by pulsed laser deposition followed by topotactic reduction. Electrical contacts were deposited through stencil masks on a ~220 K cold stage. Thermal baking of the photoresist was replaced by room-temperature vacuum drying, after which a disc-shaped eight-terminal device was defined by aligned laser direct-write lithography and finalized by inductively coupled plasma etching at ~250 K. The resulting devices retain a robust superconducting transition, with $T_{c,onset}$ = 23.5 K. Representative temperature-dependent normalized longitudinal resistance curves, $R_L(T)/R(30\ \mathrm{K})$, measured along different in-plane directions are shown in Fig. 1(c). Additional details are given in Fig. S2 of the Supplemental Material [40].

Zero-field nonreciprocity provides a phase-sensitive transport probe of superconductivity. Here, intrinsic zero-field superconducting nonreciprocity in $Sm_{0.95-x}Ca_{0.05}Eu_xNiO_2$ is independently established by two complementary a.c. readouts, rectified voltage $V_{d.c.}$ and second-harmonic voltage $V^{2\omega}$ (Figs. 1(d) and 1(e)) [2, 23, 33, 41]. For a nonreciprocal conductor whose resistance follows $R(I) = R_0 (1+\gamma I)$, where $\gamma$ is the nonreciprocal coefficient, an a.c. drive $I(t) = I_0\sin\omega t$ yields

$$V(t) = V_{\text{d.c.}} + V^{1\omega} + V^{2\omega} = (\gamma R_0 I_0^2)/2 + R_0 I_0 \sin\omega t - (\gamma R_0 I_0^2)/2\cos(2\omega t). \tag{1}$$

The reciprocal response contributes only to the fundamental voltage $V^{1\omega} = R_0 I_0 \sin\omega t$, whereas the nonreciprocal term generates both a rectified d.c. voltage $V_{\text{d.c.}} = (\gamma R_0 I_0^2)/2$ and a second-harmonic voltage $V^{2\omega} = -1/2(\gamma R_0 I_0^2)\cos(2\omega t)$.

The two a.c. readouts probe the same nonreciprocal response under different control conditions. The second-harmonic measurement first establishes zero-field nonreciprocity. Fig. 1(d) shows $V^{2\omega}$ measured at fixed $I_{\text{a.c.}}$ while temperature and magnetic field tune the superconducting state [10]. The zero-field $V^{2\omega}$ is absent in the normal state, emerges across the superconducting transition, peaks at 14 K and vanishes again upon entering the zero-resistance state. With increasing $B_{\perp}$, the peak shifts to lower temperature and is progressively suppressed. Rectification measurements further resolve its current-amplitude evolution. Fig. 1(e) instead shows rectification $V_{\text{d.c.}}$ as $I_{\text{a.c.}}$ is swept at fixed temperature and field. $V_{\text{d.c.}}$ appears in the dissipative current range where the positive- and negative-current branches of *I-V* characteristics are inequivalent [33, 41]. It vanishes both below the onset of dissipation and after the superconducting nonlinearity is suppressed at higher current, thereby defining a rectification window. With increasing temperature, this window shifts toward lower current as the superconducting critical current decreases. Figs. 1(d) and 1(e) thus provide temperature- and current-dependent views of the same superconducting nonreciprocal regime.

In our results, both signals remained below the experimental resolution outside the superconducting regime (Figs. 1(d) and 1(e)), establishing zero-field superconducting nonreciprocity in capping-free $\text{Sm}_{0.95-x}\text{Ca}_{0.05}\text{Eu}_x\text{NiO}_2$. Notably, zero-field nonreciprocity is intrinsically tensorial [23, 24], whereas conventional measurements sample only one angular projection of this tensor, leaving its in-plane angular structure unresolved. Moreover, phase coherence and pairing robustness possess independent symmetry fingerprints. Establishing how these superconducting energy scales shape nonreciprocity therefore requires comparing all three responses on a common angular basis.

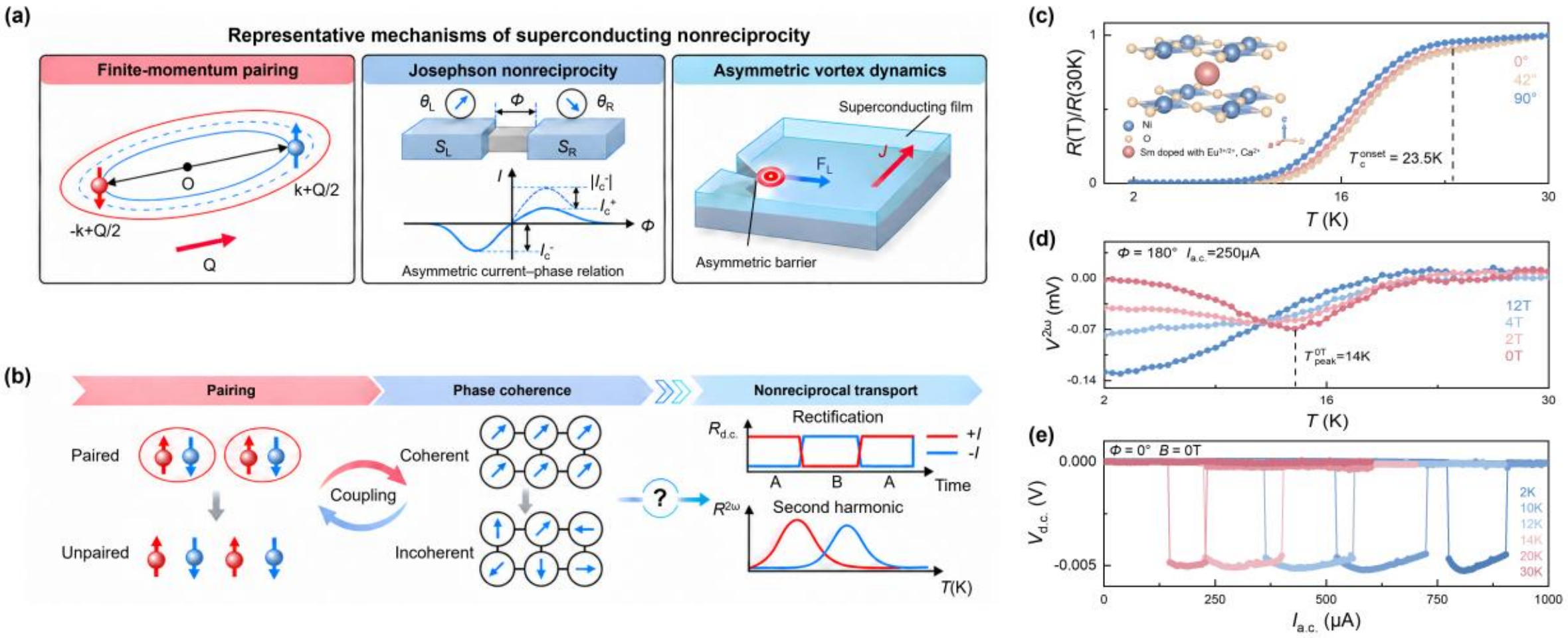

FIG. 1. Superconducting order and zero-field nonreciprocity in $Sm_{0.95-x}Ca_{0.05}Eu_xNiO_2$. (a) Representative mechanisms of superconducting nonreciprocity, including finite-momentum pairing, asymmetric Josephson current–phase relations and asymmetric vortex dynamics, motivating a common perspective based on the superconducting order parameter, $\Delta = |\Delta|e^{i\theta}$. (b) Conceptual illustration of Cooper pairing, phase coherence and their coupling, and the question of how these ingredients shape nonreciprocal transport. The rectification and second-harmonic curves are schematic. (c) Normalized longitudinal resistance, $R_{\parallel}(T)/R(30\ \mathrm{K})$, measured along different $\phi$, showing a robust superconducting transition with $T_{c,onset}$ = 23.5 K. Inset, crystal structure of $Sm_{0.95-x}Ca_{0.05}Eu_xNiO_2$. (d) Temperature dependence of the longitudinal second-harmonic voltage, $V_{\parallel}^{2\omega}(T)$, measured at $\phi = 180°$ under perpendicular magnetic fields $B_{\perp}$ = 0–12 T. (e) Rectified d.c. voltage, $V_{d.c.}$, as a function of $I_{a.c.}$, measured at $\phi = 0°$ and selected temperatures across the superconducting transition.

## B. Angular structure of nonreciprocity

We first employ angle-resolved second-harmonic transport to reveal an anisotropic nonreciprocal response across the superconducting transition (Figs. S7 – S16). However, its sparse angular sampling at fixed current cannot resolve the continuous angular response or probe deep within the superconducting state. Until now, the angular structures of superconductivity and nonreciprocity have remained experimentally disconnected. Here we introduce continuous angle-resolved nonreciprocity spectroscopy enabled by in-plane a.c. vector-current synthesis. Combined with angle-resolved pulsed d.c. transport introduced below, this approach maps nonreciprocity across current direction and amplitude deep within the superconducting state, establishing an experimental correlation between the superconducting order parameter and zero-field nonreciprocity.

As schematically illustrated in Fig. 2(a), a continuously rotating in-plane a.c. vector current, $I_{a.c.}(\phi, t) = |I_0|[\sin\phi\hat{x}+\cos\phi\hat{y}]\sin(\omega t)$, is synthesized by coherently superposing two orthogonal a.c. currents with the same frequency and phase, $I_x = I_0\sin\phi\sin(\omega t)$ and $I_y = I_0\cos\phi\sin(\omega t)$. Phase-locked synchronization is achieved using a high-frequency external trigger, enabling precise control of two a.c. currents up to 100 kHz. We then measure the zero-field rectified voltage, $V_{d.c.}$, to evaluate the superconducting nonreciprocity [33, 41, 42], as a function of both $I_{a.c.}$ ($f$ = 10 kHz) and $\phi$ (Supplementary Section S4). This configuration eliminates the need for complex device geometry

and yields a two-dimensional rectification map, $V_{d.c.}(I_{a.c.}, \phi)$, including deep in the zero-resistance state where conventional probes become largely insensitive.

At 2 K, zero-field $V_{d.c.}$ is measured while $I_{a.c.}$ increases from 0 to 1.1 mA along different in-plane directions $\phi$ (Fig. 2(b)). Fig. 2(c) shows the complete dataset of $V_{d.c.}(I_{a.c.})$ at various values of $\phi$, plotted as a color map in the $I_{a.c.}$-$\phi$ plane. Intriguingly, two distinct rectification windows are resolved, both strongly anisotropic, bounded by dashed curves in Fig. 2(c). Along some directions, only one broadened window is observed, consistent with partial overlap of these two contributions. Both windows are confined to the superconducting regime, with their onset and offset boundaries varying strongly with $\phi$.

We separate the response into low-current and high-current regimes and extract their polar maps independently (Figs. 2(d) and 2(e)). Both regimes exhibit the expected $2\pi$-periodic polarity, with $V_{d.c.}(\phi+\pi) = -V_{d.c.}(\phi)$, consistent with previous nonreciprocal measurements. More importantly, the envelope of low-current rectification window is dominated by a twofold anisotropy, whereas the envelope of high-current window is governed mainly by a fourfold pattern. Both windows remain confined to the superconducting regime, with their boundaries evolving systematically with temperature and magnetic field (Fig. S4 and S21).

This current window in which $V_{d.c.}$ emerges is an inherent feature of nonreciprocal superconducting state (Figs. 2(b) and 2(c)). Rectification is absent at low current, when the complete a.c. cycle remains dissipationless, and vanishes again at high current, when superconductivity is suppressed in both directions and the system returns to a reciprocal normal state. The rectification window therefore reflects the range over which superconductivity-related fluctuations become active, and constitutes an essential attribute of superconducting nonreciprocity rather than a secondary measurement detail. The emergence of two such windows further reveals at least two distinct nonreciprocal thresholds, potentially associated with different superconducting processes.

Systematic angle-resolved studies of zero-field nonreciprocity in unconventional superconducting states remain scarce. Existing work has largely emphasized responses associated with pre-existing normal-state symmetry breaking or enhanced by vortex dynamics [23, 43], while limited angular resolution has left the full in-plane angular structure and the underlying physics unresolved. Our continuous angle-resolved rectification measurement instead captures the full $I_{a.c.}$-$\phi$ landscape of nonreciprocity that emerges from the superconducting state itself. The central question is therefore whether the low- and high-current nonreciprocal windows reflect distinct superconducting degrees of freedom, as introduced below.

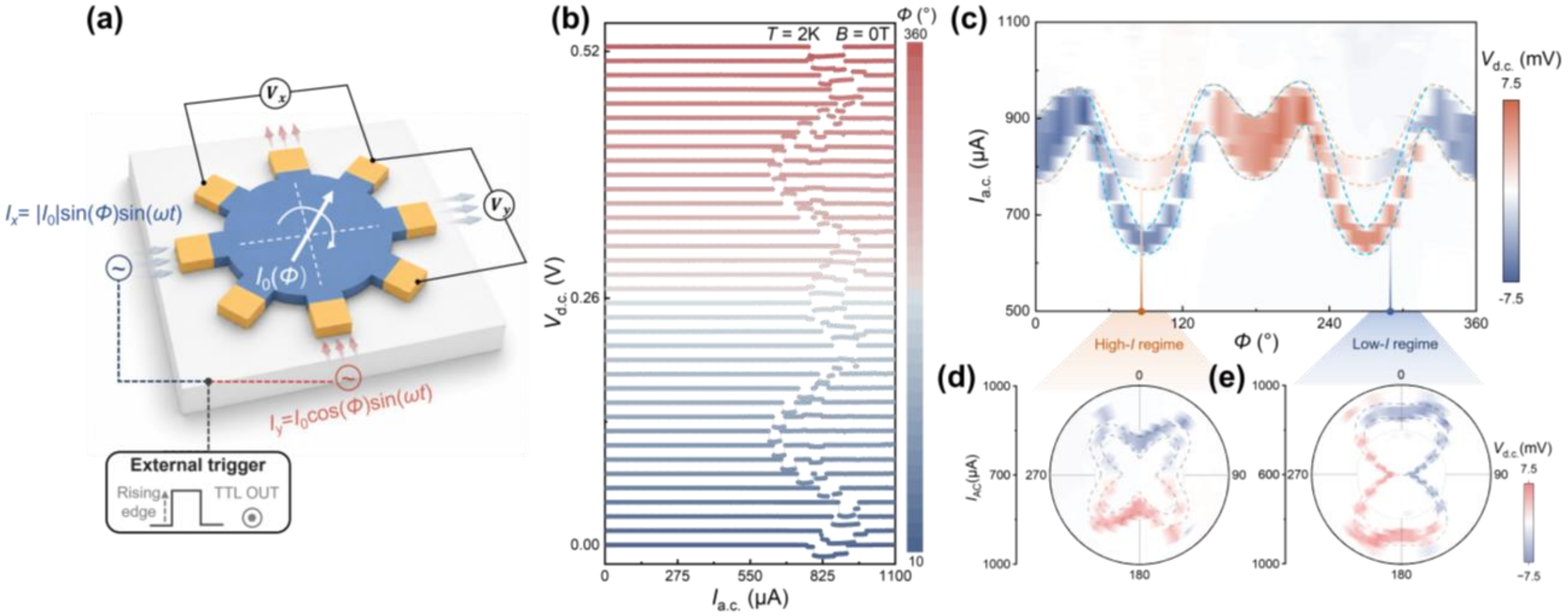

FIG. 2. Continuous angle-resolved rectification spectroscopy in $Sm_{0.95-x}Ca_{0.05}Eu_xNiO_2$. (a) Schematic of continuous angle-resolved nonreciprocal measurement. (b) Angle-dependent rectification voltage $V_{d.c.}$ measured as a function of a.c. current amplitude $I_{a.c.}$ at zero external magnetic field, with the in-plane current direction varied from 10° to 360°. Traces are vertically offset for clarity. (c) Contour map of $V_{d.c.}$ ($\phi$, $I_{a.c.}$), revealing the current-driven onset of rectification and two distinct rectification windows. The rectification envelope evolves from a predominantly twofold symmetry in the low-current regime to a fourfold symmetry in the high-current regime. (d), (e) Polar contour maps of the rectification voltage from the high-current (d) and low-current (e) rectification regimes, respectively.

## C. Distinct symmetries of phase coherence and pairing robustness

The two-stage rectification (Fig. 2) establishes that superconducting nonreciprocity in $Sm_{0.95-x}Ca_{0.05}Eu_xNiO_2$ involves more than one superconductivity-related energy scale. To reveal the microscopic origin underlying this two-stage anisotropic rectification, we independently assessed phase stiffness and pairing robustness using angle-resolved pulsed d.c. transport. In the low-current nonlinear regime, the nonlinear $I$-$V$ response probes phase stiffness, $J_s$, through the Berezinskii-Kosterlitz-Thouless (BKT) transition. In the high-current regime, resistive breakdown defines the depairing-limit critical current, $I_c$, associated with the robustness of the superconducting condensate against pair breaking. Comparing these two d.c. benchmarks with the a.c. rectification resistance, $R_{\parallel}^{d.c.}(\phi) = V_{\parallel}^{d.c.}(\phi)/I_{a.c.}$, allows us to test whether the two rectification regimes are related to distinct superconducting processes.

The low-current benchmark is anchored by the angular dependence of the phase stiffness. In a two-dimensional superconductor, the BKT transition occurs when vortex-antivortex unbinding destroys quasi-long-range phase coherence, characterized by a discontinuous jump in the phase stiffness $J(T_{BKT}^{-}) = 2k_BT_{BKT}/\pi$. Utilizing angle-resolved nonlinear $I$-$V$ characteristics $V \propto I^{\alpha(T)}$, we extract the BKT transition temperature $T_{BKT}(\phi)$ using the standard $\alpha = 3$ criterion. $T_{BKT}(\phi)$ exhibits a pronounced C2 anisotropy, with maxima along 0° and 180° and minima along 90° and 270° (Fig. 3(b)). Remarkably, the low-current rectification, extracted independently from the present a.c. measurement (Fig. 3(c)), exhibits the same twofold symmetry and principal axis as $T_{BKT}(\phi)$. The matching twofold symmetry and principal axis support a phase-coherence-related origin of the low-current rectification window. The low-current rectification may arise from asymmetric vortex–antivortex unbinding before the pairing amplitude is appreciably suppressed.

The high-current benchmark is provided by the depairing scale. Large pulsed d.c. currents were used to drive the superconducting condensate toward the depairing limit, thereby suppressing superconductivity and restoring normal transport. The depairing critical current, $I_c$, was identified as the maximum of $\mathrm{d}V/\mathrm{d}I$ across the resistive jump, whereas short current pulses were adopted to reduce Joule heating. In contrast to the twofold phase stiffness $J(\phi)$, the angle-resolved depairing current, $I_c(\phi)$, exhibits a dominant fourfold anisotropy, peaking near 45° with minima at 0° (Fig. 3(d), see Fig. S22 for details). Crucially, the high-current rectification response, extracted independently from our a.c. spectroscopy, reproduces the symmetry and principal axes of $I_c(\phi)$ (Fig. 3(e)). This correspondence suggests that the high-current rectification anisotropy follows the angular variation of superconducting pairing stability.

Taken together, the angle-resolved d.c. benchmarks decode the physical origins of the two current-separated nonreciprocal regimes. The low-current twofold rectification envelope follows the phase-stiffness scale set by $T_{\mathrm{BKT}}$, whereas the high-current fourfold rectification envelope tracks the depairing scale associated with pair-breaking robustness. The two rectification windows are therefore selectively shaped by distinct superconducting scales. This separation reveals that zero-field superconducting nonreciprocity in $\mathrm{Sm}_{0.95-x}\mathrm{Ca}_{0.05}\mathrm{Eu}_x\mathrm{NiO}_2$ selectively probes phase coherence and pairing robustness at different current scales, providing a current-window-selective paradigm for disentangling the intertwined phase and amplitude dynamics in an anisotropic unconventional superconductor.

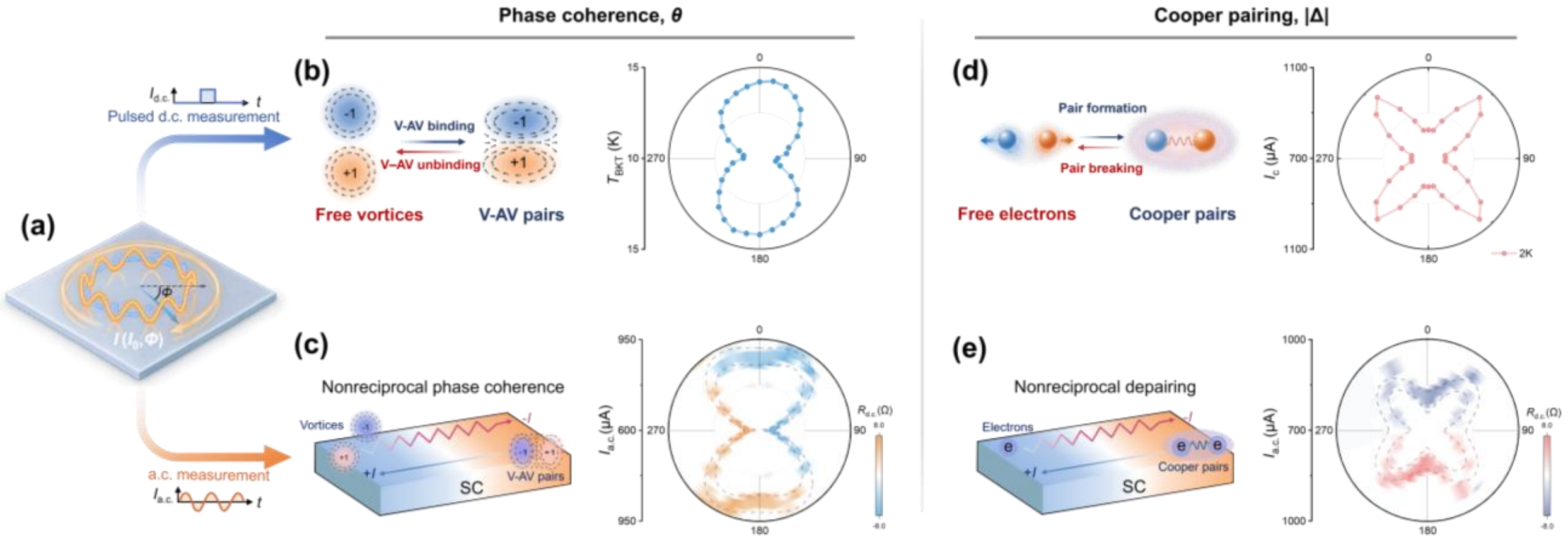

FIG. 3. Distinct roles of phase coherence and pairing in superconducting nonreciprocity. (a) Schematic of complementary angle-resolved measurements. Pulsed d.c. transport quantifies the angular dependence of phase coherence and pairing stability, whereas a.c. rectification spectroscopy resolves nonreciprocity as a function of current polarity and amplitude. (b) The BKT temperature, $T_{\mathrm{BKT}}$ ($\phi$), exhibits twofold symmetry and reveals the phase-coherence transition associated with vortex–antivortex binding. (c) Proposed phase-relaxation mechanism (left) and polar map of the low-current rectification resistance, $R_{\parallel}^{\mathrm{d.c.}} = V_{\parallel}^{\mathrm{d.c.}}/I_{\mathrm{a.c.}}$ (right), whose predominantly twofold envelope follows the angular dependence of $T_{\mathrm{BKT}}$ ($\phi$), supporting a phase-coherence-related origin of low-current nonreciprocity (left). (d) Schematic of Cooper-pair formation and breaking, together with the angular dependence of the depairing-limit critical current, $I_{\mathrm{c}}$ ($\phi$), at 2 K. The predominantly fourfold anisotropy of $I_{\mathrm{c}}$ ($\phi$) reflects the angular dependence of pairing stability. (e) High-current rectification map (right), whose predominantly fourfold envelope follows the angular dependence of $I_{\mathrm{c}}$ ($\phi$), supporting a pairing-stability-related origin. The accompanying schematic illustrates the proposed nonreciprocal depairing mechanism (left), in which opposite supercurrents encounter unequal stability limits of the paired state.

## D. Conceptual device design toward superconducting demultiplexers

The above results uncover how superconducting nonreciprocity couples to distinct superconducting energy scales. Moreover, the angle–current rectification landscape enables two-dimensional control of the rectified output through the current amplitude and direction. This capability motivates us to move beyond conventional scalar-control schemes and explore a new paradigm for superconducting quantum circuits.

Scaling superconducting quantum processors is constrained by the growing number of cryogenic lines required to address individual qubits, which increases wiring, thermal and packaging overheads [44, 45]. Cryogenic demultiplexers alleviate this bottleneck by routing shared inputs to selected local branches, relaxing the one-to-one correspondence between room-temperature control lines and cryogenic qubits [46, 47]. Existing implementations, however, generally rely on multistage superconducting switching networks. For example, a recently demonstrated 1-input–8-output superconducting demultiplexer requires 3 splitting stages, 14 Josephson field-effect transistors and 6 gate-control lines [48]. More generally, the number of switches follows $U = 2^{M+1}-2 = 2O-2$, where $M$ is the number of splitting stages and $O = 2^M$ the number of outputs, therefore, increasing the outputs still requires proportionally more switching and gate-control hardware.

Here we introduce a complementary addressing principle based on intrinsic anisotropic rectification. Two orthogonal, phase-locked a.c. currents synthesize a continuously tunable in-plane vector $I_{\text{a.c.}}(\phi)$. The vector itself carries the address: $\phi$ specifies the selected direction, whereas $I_{\text{a.c.}}$ selects the low- or high-current rectification window. The measured angle–current rectification map defines the transfer function $V_{\text{d.c.}} = T(I_{\text{a.c.}}, \phi)$ (Fig. 4(a)). We tested representative points within this operating space. At $I_{\text{a.c.}} = 650$ μA, alternating $\phi$ between 90° and 180° reversibly switches the device between negative and near-zero rectification (Fig. 4(b)). Increasing $I_{\text{a.c.}}$ to 850 μA activates a distinct window, rotates the active rectification direction by 90° and produces a positive output (Fig. 4(c)). Repeated cycling confirms stable and reversible control. These measurements represent selected cuts through the continuous angle–current landscape rather than the full set of accessible states.

Building on this response, we propose a conceptual device design for vector-addressed cryogenic demultiplexing (Fig. 4(d)). Differently oriented rectifying cells share two orthogonal current buses, with $\phi$ selecting the output branch and $I_{\text{a.c.}}$ selecting the addressing mode. Conventional superconducting demultiplexers control multiple qubits through cascaded networks of gated Josephson switches, thus their hardware complexity continues to grow with the number of outputs. By encoding the output address in the direction of a current vector, our concept could allow a single anisotropic rectifying node to select different branches, potentially replacing much of the switching network with one device [46 – 48].

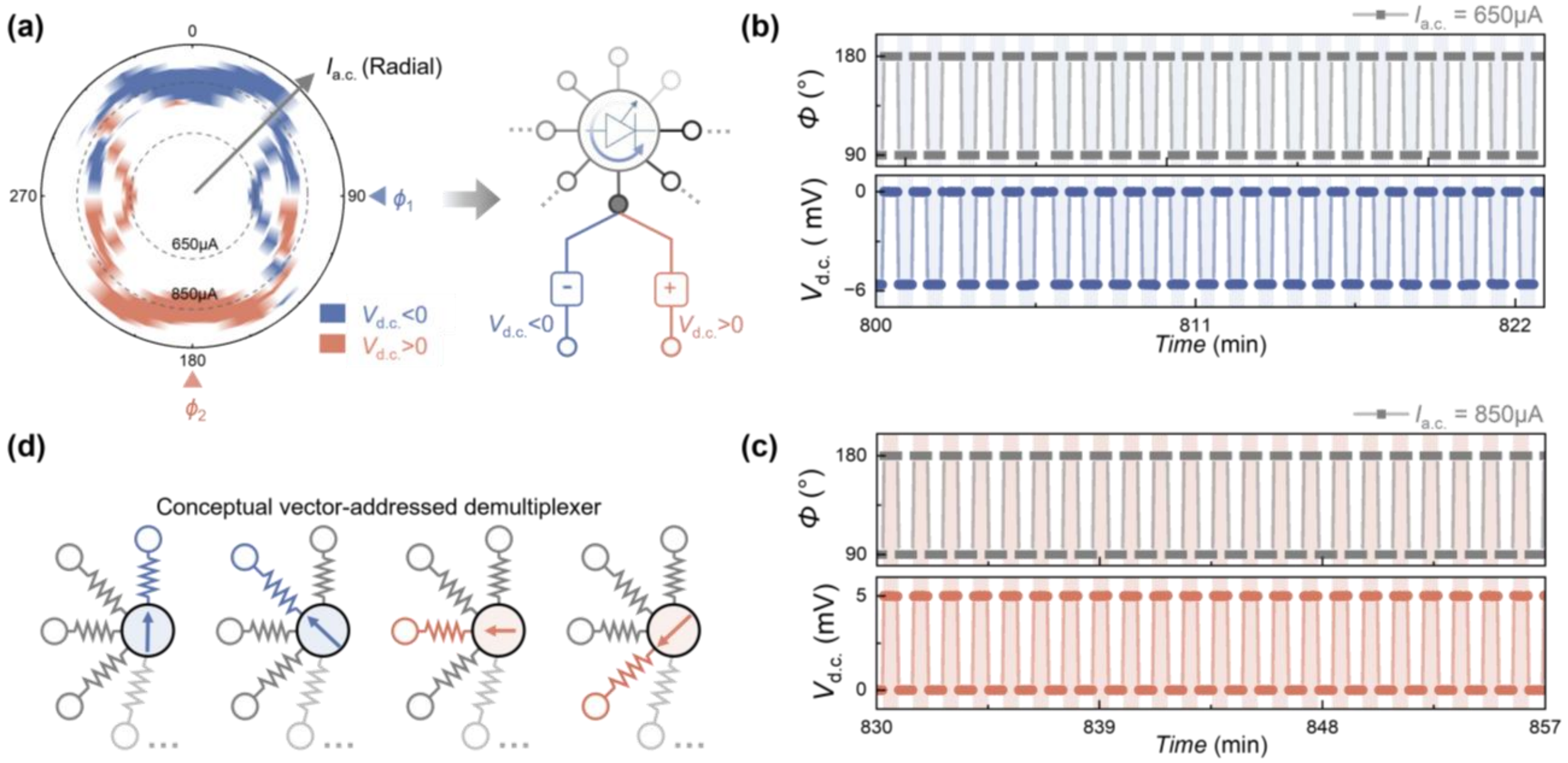

FIG. 4. Field-free, current-vector-reconfigurable superconducting rectifier. (a) Schematic operation map of the current-vector-reconfigurable rectifier (left) and a conceptual anisotropic rectifying device enabled by the joint control of current amplitude and direction (right). $I_{a.c.}$ (radial) selects the low- or high-current rectification window, while $\phi$ determines whether the output is negative, zero or positive. Blue and red denote negative and positive rectification, respectively, and white denotes the zero-voltage state. The schematic on the right illustrates how this $I_{a.c.}$–$\phi$ control routes positive and negative rectified outputs into separate branches. (b) Repeated switching of the in-plane current direction $\phi$ between 90° and 180° at a fixed a.c. current amplitude $I_{a.c.}$ = 650 μA, measured at $T$ = 2 K and zero magnetic field. The longitudinal rectified voltage, $V_{d.c.}$, reversibly switches between a zero-voltage state at $\phi$ = 180° and a negative rectification state at $\phi$ = 90°. (c) Corresponding switching response at $I_{a.c.}$ = 850 μA. Increasing the drive amplitude rotates the active rectification axis by 90° and reverses the output polarity. Positive rectification occurs at $\phi$ = 180°, whereas $\phi$ = 90° remains in the zero-voltage state. The repeated switching cycles demonstrate stable control of the rectified output by the current direction. (d) Conceptual vector-addressed demultiplexer based on differently oriented rectifying cells.

## III. DISCUSSION

In unconventional superconductivity, a recurring question is how phase coherence and Cooper pairing shape the superconducting nonreciprocity [49]. Superconducting fluctuations can strongly enhance nonreciprocity near the superconducting transition, as demonstrated in gated $MoS_2$ [10]. Josephson-inductance measurements have linked superfluid nonreciprocity to an asymmetric current–phase relation [11], while real-space imaging in Nb/EuS bilayers has identified asymmetric vortex dynamics as a microscopic origin of nonreciprocity [34]. Field-dependent Josephson interference has further resolved finite Cooper-pair momentum and linked it to critical-current nonreciprocity [7]. These measurements established intriguing connections between phase coherence, pairing and nonreciprocity, but did not resolve the angular character of this relationship, which is essential for determining whether nonreciprocity follows phase coherence or pairing. Although temperature-scaling analyses have indicated contributions from pairing-amplitude fluctuations and vortex dynamics [16], direct experimental evidence is so far missing.

Our measurements resolve the angular and current-amplitude dependence of zero-field nonreciprocal transport and enable direct comparison with phase coherence and pairing robustness in the same device. The low-current rectification exhibits a twofold angular envelope that tracks the anisotropic phase coherence, suggesting nonreciprocal phase relaxation while pairing remains comparatively robust. Possible mechanisms include magnetically induced asymmetry in vortex entry or motion [34], potentially enabled by the intrinsic magnetism in $Sm_{0.95-x}Ca_{0.05}Eu_xNiO_2$ together with spatial asymmetry [50], or an asymmetric vortex–antivortex Hall response in a noncentrosymmetric potential [25]. Anisotropic phase stiffness could modulate the barriers to vortex-mediated phase relaxation [10], thereby shaping the twofold rectification envelope. The high-current nonlinearity exhibits a fourfold envelope correlated with the angular dependence of depairing current. Within the depairing scenario, broken time-reversal and spatial symmetries can allow unequal depairing thresholds [8, 14], potentially through coupling to a coexisting symmetry-breaking electronic order or finite-momentum paired state [6, 7, 9]. The anisotropic robustness of pairing would then shape the fourfold high-current envelope. Although these observations point toward distinct roles of phase coherence and pairing in superconducting nonreciprocity, they do not uniquely identify the underlying symmetry-breaking order. In nickelates, coupling between multiband electronic structure [32], low superfluid density [51], pairing and coexisting electronic orders [22, 28, 30, 31] may complicate this scenario, motivating further microscopic theory and experiments.

Several independent observations support a superconducting origin of the nonreciprocal response. The rectified voltage and the second-harmonic signal are both restricted to the superconducting transition and exhibit consistent temperature and angular evolution (Fig. S17). Their principal axes do not follow the electrode geometry, and the current-dependent polarity reversals cannot be reproduced by a fixed contact-asymmetry or geometric-misalignment contribution. The low- and high-current rectification windows also follow independently established phase-stiffness and depairing scale, respectively. Extrinsic explanations based on trapped flux, heating, fabrication, contact or strain are therefore difficult to reconcile with the dataset (Supplemental Material, Sec. S5).

The angle–current rectification map in $Sm_{0.95-x}Ca_{0.05}Eu_xNiO_2$ also offers a promising route to quantum devices. Current amplitude selects the active rectification window, whereas current direction sets the polarity and hence the output state. The current vector can therefore carry the output address, potentially replacing part of a cascaded network of locally gated switches. This idea forms the basis of the field-free cryogenic superconducting demultiplexer proposed here. The relatively high $T_c$ and thin-film compatibility of Eu/Ca-doped nickelates could further support its operation at higher temperatures.

# IV. CONCLUSION

In summary, we demonstrate zero-field superconducting nonreciprocity in capping-free nickelate microdevices through cryogenic microfabrication and continuous angle-resolved nonreciprocal spectroscopy. The low- and high-current rectification windows exhibit predominantly twofold and fourfold angular envelopes, respectively, corresponding to the distinct anisotropies of independently measured benchmarks of phase coherence and pairing robustness. This correspondence supports distinct roles for phase coherence and pairing robustness in shaping nonreciprocal transport across different current regimes. These findings provide an experimental basis for understanding superconducting nonreciprocity in terms of the phase and amplitude of the superconducting order parameter. Current-vector control further enables a reconfigurable field-free superconducting rectifier with selectable polarity and operating windows, providing a prototype for programmable cryogenic electronics.

# V. METHODS

## A. Growth of $Sm_{0.95-x}Ca_{0.05}Eu_xNiO_2$ thin films

Polycrystalline $Sm_{0.75}Eu_{0.20}Ca_{0.05}NiO_3$ targets were prepared by solid-state reaction from stoichiometric $Sm_2O_3$, $Eu_2O_3$, $CaCO_3$ and NiO powders. The powders were calcined at 900 °C for 10 h, reground and sintered at 1250 °C for 10 h in air, followed by regrinding, pelletization and a second identical sintering step. Epitaxial perovskite precursor films (~9 nm thick) were deposited on $(LaAlO_3)_{0.3}(SrAl_{0.5}Ta_{0.5}O_3)_{0.7}$ (LSAT) (001) substrates by pulsed-laser deposition using a KrF excimer laser (248 nm). The substrate temperature, oxygen pressure, laser fluence and repetition rate were 600 °C, 200 mTorr, 2.2 J $cm^{-2}$ and 5 Hz, respectively. Infinite-layer $Sm_{0.75}Eu_{0.20}Ca_{0.05}NiO_2$ films were obtained by topotactic reduction using 0.1 g $CaH_2$ per film in sealed tubes at 310–330 °C for 80–90 min, followed by cooling to room temperature.

## B. Continuous angle-resolved rectification spectroscopy

Rectification was measured on a circular eight-terminal device using two Keithley 6221 current sources operating at 10 kHz. Both sources were externally triggered by a Tektronix AFG3252 generator to synchronize their frequencies and phases. For an in-plane current direction $\phi$, the orthogonal components were $I_x(t)=I_0\sin\phi\sin(\omega t)$ and $I_y(t)=I_0\cos\phi\sin(\omega t)$, where $I_0$ is the peak amplitude of the resultant current. Two Keithley 2182A nanovoltmeters simultaneously measured the rectified voltage components. The longitudinal response was reconstructed as $V_{\parallel}^{\text{d.c.}}=V_x^{\text{d.c.}}\sin\phi + V_y^{\text{d.c.}}\cos\phi$. The device geometry and coordinate convention are shown in Fig. 2(a).

At 2 K and zero applied magnetic field, $I_0$ was swept from 0 to 1.1 mA and $\phi$ from 10° to 360° in 10° increments. The same scans were repeated at 4, 6, 10 and 12 K and, separately, at 2 K under perpendicular fields of 0, 2, 4, 6 and 8 T. Temperature-dependent traces were also measured at 0°, 70°, 90° and 110°. Opposite current directions were compared to check the expected polarity reversal. Rectification and second-harmonic responses were compared at matched temperatures and a peak current of 250 μA in zero field, using excitation frequencies of 10 kHz and 17.777 Hz, respectively.

## C. Pulsed d.c. superconducting benchmarks

Independent superconducting benchmarks were obtained by angle-resolved pulsed d.c. transport on the same sample. Low-current $I$–$V$ curves measured at different temperatures and current directions were fitted to $V \propto I^{\alpha(T,\phi)}$. The exponent $\alpha$ was extracted from the slope on logarithmic axes, and $T_{\mathrm{BKT}}(\phi)$ was determined using the $\alpha=3$ criterion [22]. The phase stiffness immediately below the transition was estimated from the universal jump relation $J_{\mathrm{s}}(T_{\mathrm{BKT}}, \phi)=2k_{\mathrm{B}}T_{\mathrm{BKT}}(\phi)/\pi$. High-current pulsed $I$–$V$ and differential-resistance measurements at different temperatures and in-plane directions provided a complementary benchmark of pairing stability. The critical current $I_{\mathrm{c}}(\phi)$ was defined by the maximum in $\mathrm{d}V/\mathrm{d}I$ across the resistive transition. Short pulses with a low duty cycle were used to reduce average Joule heating and its influence on the measured threshold. These independently determined angular scales were compared with the low- and high-current rectification envelopes, respectively.

## ACKNOWLEDGMENTS

The authors would like to thank Kun Jiang, Xilin Feng, Yi Cui and Yang Wang for fruitful discussions.

This work was supported by the National Natural Science Foundation of China (52525208), Key Research and Development Program from the Ministry of Science and Technology (2023YFA1406301), Sichuan Science and Technology Program (2026NSFSCZY0033), Sichuan Science and Technology Program (2024ZYD0164), National Natural Science Foundation of China (12274061), and National Natural Science Foundation of China (525B2031).

L.Q. conceived the project and supervised the overall research. M.Y.X. developed the continuous angle-resolved nonreciprocal measurement technique, with assistance from Y.T.G. and P.L. M.Y.X. developed the cryogenic, capping-free nanofabrication method for metastable superconducting nickelate films. J.L.W., X.F.F. and L.Q. grew the infinite-layer nickelate films. M.Y.X. performed the angle-resolved reciprocal and nonreciprocal transport measurements. J.L.W. and X.F.F. performed the structural characterization, with guidance from L.Q. G.M.Z. and J.P.H. provided theoretical guidance and contributed to the interpretation and discussion of the results. M.Y.X. and L.Q. analyzed the data and wrote the manuscript, with input from J.L.W., Y.T.G., X.F.F., K.Z., H.Q.L., P.L., J.P.H.

## DATA AVAILABILITY

The data that support the plots within this paper and other findings of this study are available from the corresponding author upon reasonable request.

## CONFLICTS OF INTEREST

The authors declare no competing financial interests.

# REFERENCES

[1] M. Davydova, M. Geier, and L. Fu, Nonreciprocal superconductivity, Sci. Adv. **10**, eadr4817 (2024).

[2] F. Ando, Y. Miyasaka, T. Li, J. Ishizuka, T. Arakawa, Y. Shiota, T. Moriyama, Y. Yanase, and T. Ono, Observation of superconducting diode effect, Nature **584**, 373 (2020).

[3] H. Wu, Y. Wang, Y. Xu, P. K. Sivakumar, C. Pasco, U. Filippozzi, S. S. P. Parkin, Y.-J. Zeng, T. McQueen, and M. N. Ali, The field-free Josephson diode in a van der Waals heterostructure, Nature **604**, 653 (2022).

[4] M. Castellani, O. Medeiros, A. Buzzi, R. A. Foster, M. Colangelo, and K. K. Berggren, A superconducting full-wave bridge rectifier, Nat. Electron. **8**, 417 (2025).

[5] J. Ingla-Aynés, Y. Hou, S. Wang, E.-D. Chu, O. A. Mukhanov, P. Wei, and J. S. Moodera, Efficient superconducting diodes and rectifiers for quantum circuitry, Nat. Electron. **8**, 411 (2025).

[6] J.-X. Lin, P. Siriviboon, H. D. Scammell, S. Liu, D. Rhodes, K. Watanabe, T. Taniguchi, J. Hone, M. S. Scheurer, and J. I. A. Li, Zero-field superconducting diode effect in small-twist-angle trilayer graphene, Nat. Phys. **18**, 1221 (2022).

[7] B. Pal et al., Josephson diode effect from Cooper pair momentum in a topological semimetal, Nat. Phys. **18**, 1228 (2022).

[8] N. F. Q. Yuan and L. Fu, Supercurrent diode effect and finite-momentum superconductors, Proc. Natl. Acad. Sci. USA **119**, e2119548119 (2022).

[9] T. Le et al., Superconducting diode effect and interference patterns in kagome $CsV_3Sb_5$, Nature **630**, 64 (2024).

[10] R. Wakatsuki, Y. Saito, S. Hoshino, Y. M. Itahashi, T. Ideue, M. Ezawa, Y. Iwasa, and N. Nagaosa, Nonreciprocal charge transport in noncentrosymmetric superconductors, Sci. Adv. **3**, e1602390 (2017).

[11] C. Baumgartner et al., Supercurrent rectification and magnetochiral effects in symmetric Josephson junctions, Nat. Nanotechnol. **17**, 39 (2022).

[12] S. Matsuo, T. Imoto, T. Yokoyama, Y. Sato, T. Lindemann, S. Gronin, G. C. Gardner, M. J. Manfra, and S. Tarucha, Josephson diode effect derived from short-range coherent coupling, Nat. Phys. **19**, 1636 (2023).

[13] Z. Huang et al., Directional-dependent Berezinskii–Kosterlitz–Thouless transition at $EuO/KTaO_3(111)$ interfaces, Commun. Phys. **9**, 202 (2026).

[14] A. Daido, Y. Ikeda, and Y. Yanase, Intrinsic superconducting diode effect, Phys. Rev. Lett. **128**, 037001 (2022).

[15] N. Nunchot and Y. Yanase, Nonlinear diode effect and Berezinskii-Kosterlitz-Thouless transition in purely two-dimensional noncentrosymmetric superconductors, Phys. Rev. B **111**, 094515 (2025).

[16] Y. M. Itahashi, T. Ideue, Y. Saito, S. Shimizu, T. Ouchi, T. Nojima, and Y. Iwasa, Nonreciprocal transport in gate-induced polar superconductor $SrTiO_3$, Sci. Adv. **6**, eaay9120 (2020).

[17] J. Ma, R. Zhan, and X. Lin, Superconducting diode effects: mechanisms, materials and applications, Adv. Phys. Res. **4**, 2400180 (2025).

[18] M. Sigrist and K. Ueda, Phenomenological theory of unconventional superconductivity, Rev. Mod. Phys. **63**, 239 (1991).

[19] P. O. Sprau, A. Kostin, A. Kreisel, A. E. Böhmer, V. Taufour, P. C. Canfield, S. Mukherjee, P. J. Hirschfeld, B. M. Andersen, and J. C. S. Davis, Discovery of orbital-selective Cooper pairing in FeSe, Science **357**, 75 (2017).

[20] S. Yonezawa, K. Tajiri, S. Nakata, Y. Nagai, Z. Wang, K. Segawa, Y. Ando, and Y. Maeno, Thermodynamic evidence for nematic superconductivity in $Cu_xBi_2Se_3$, Nat. Phys. **13**, 123 (2017).

[21] Z.-X. Shen et al., Anomalously large gap anisotropy in the a-b plane of $Bi_2Sr_2CaCu_2O_{8+\delta}$, Phys. Rev. Lett. **70**, 1553 (1993).

[22] M. Xu et al., Anisotropic phase stiffness in infinite-layer nickelates superconductors, Nat. Commun. **16**, 6780 (2025).

[23] N. J. Zhang, J.-X. Lin, D. V. Chichinadze, Y. Wang, K. Watanabe, T. Taniguchi, L. Fu, and J. I. A. Li, Angle-resolved transport non-reciprocity and spontaneous symmetry breaking in twisted trilayer graphene, Nat. Mater. **23**, 356 (2024).

[24] K. Kang, T. Li, E. Sohn, J. Shan, and K. F. Mak, Nonlinear anomalous Hall effect in few-layer $WTe_2$, Nat. Mater. **18**, 324 (2019).

[25] Y. M. Itahashi, T. Ideue, S. Hoshino, C. Goto, H. Namiki, T. Sasagawa, and Y. Iwasa, Giant second harmonic transport under time-reversal symmetry in a trigonal superconductor, Nat. Commun. **13**, 1659 (2022).

[26] S. L. E. Chow, Z. Luo, and A. Ariando, Bulk superconductivity near 40 K in hole-doped $SmNiO_2$ at ambient pressure, Nature **642**, 58 (2025).

[27] J. Fowlie et al., Intrinsic magnetism in superconducting infinite-layer nickelates, Nat. Phys. **18**, 1043 (2022).

[28] C. C. Tam et al., Charge density waves in infinite-layer $NdNiO_2$ nickelates, Nat. Mater. **21**, 1116 (2022).

[29] H. Ji et al., Rotational symmetry breaking in superconducting nickelate $Nd_{0.8}Sr_{0.2}NiO_2$ films, Nat. Commun. **14**, 7155 (2023).

[30] M. Rossi et al., A broken translational symmetry state in an infinite-layer nickelate, Nat. Phys. **18**, 869 (2022).

[31] C. T. Parzyck et al., Absence of $3a_0$ charge density wave order in the infinite-layer nickelate $NdNiO_2$, Nat. Mater. **23**, 486 (2024).

[32] M. Hepting et al., Electronic structure of the parent compound of superconducting infinite-layer nickelates, Nat. Mater. **19**, 381 (2020).

[33] Y.-Y. Lyu et al., Superconducting diode effect via conformal-mapped nanoholes, Nat. Commun. **12**, 2703 (2021).

[34] A. Gutfreund et al., Direct observation of a superconducting vortex diode, Nat. Commun. **14**, 1630 (2023).

[35] D. Li, K. Lee, B. Y. Wang, M. Osada, S. Crossley, H. R. Lee, Y. Cui, Y. Hikita, and H. Y. Hwang, Superconductivity in an infinite-layer nickelate, Nature **572**, 624 (2019).

[36] B. Y. Wang, K. Lee, and B. H. Goodge, Experimental progress in superconducting nickelates, Annu. Rev. Condens. Matter Phys. **15**, 305 (2024).

[37] Y. Lee et al., Synthesis of superconducting freestanding infinite-layer nickelate heterostructures on the millimetre scale, Nat. Synth. **4**, 573 (2025).

[38] G. Krieger et al., Charge and spin order dichotomy in $NdNiO_2$ driven by the capping layer, Phys. Rev. Lett. **129**, 027002 (2022).

[39] G. Krieger, A. Raji, L. Schlur, G. Versini, C. Bouillet, M. Lenertz, J. Robert, A. Gloter, N. Viart, and D. Preziosi, Synthesis of infinite-layer nickelates and influence of the capping-layer on magnetotransport, J. Phys. D: Appl. Phys. **56**, 024003 (2023).

[40] See Supplemental Material at [URL will be inserted by publisher] for additional sample preparation and measurement details, analysis of the nonreciprocal response, control measurements, and supplementary figures; it includes Refs. [52–66].

[41] J. E. Villegas, S. Savel'ev, F. Nori, E. M. Gonzalez, J. V. Anguita, R. García, and J. L. Vicent, A superconducting reversible rectifier that controls the motion of magnetic flux quanta, Science **302**, 1188 (2003).

[42] E. Zhang et al., Nonreciprocal superconducting $NbSe_2$ antenna, Nat. Commun. **11**, 5634 (2020).

[43] W. Tian et al., Probing the fine symmetry breaking in high-temperature superconductor $Bi_2Sr_2CaCu_2O_{8+\delta}$ with angle-resolved nonreciprocal transport, ACS Appl. Mater. Interfaces **17**, 68074 (2025).

[44] F. Lecocq, F. Quinlan, K. Cicak, J. Aumentado, S. A. Diddams, and J. D. Teufel, Control and readout of a superconducting qubit using a photonic link, Nature **591**, 575 (2021).

[45] Z. Bao, Y. Li, Z. Wang, J. Wang, J. Yang, H. Xiong, Y. Song, Y. Wu, H. Zhang, and L. Duan, A cryogenic on-chip microwave pulse generator for large-scale superconducting quantum computing, Nat. Commun. **15**, 5958 (2024).

[46] R. Acharya et al., Multiplexed superconducting qubit control at millikelvin temperatures with a low-power cryo-CMOS multiplexer, Nat. Electron. **6**, 900 (2023).

[47] C. Jordan et al., A quantum computer controlled by superconducting digital electronics at millikelvin temperature, Nat. Electron. **9**, 287 (2026).

[48] A. Paghi, L. Borgongino, S. Tortorella, G. De Simoni, E. Strambini, L. Sorba, and F. Giazotto, Supercurrent time division multiplexing with solid-state integrated hybrid superconducting electronics, Nat. Commun. **16**, 8442 (2025).

[49] M. Nadeem, M. S. Fuhrer, and X. Wang, The superconducting diode effect, Nat. Rev. Phys. **5**, 558 (2023).

[50] A. J. Grutter et al., Net magnetization and inhomogeneous magnetic order in the high-$T_c$ nickelate superconductor $Sm_{1-x-y}Eu_xCa_yNiO_2$, Phys. Rev. B **114**, 194505 (2026).

[51] B. Y. Wang, S. P. Harvey, K. Lee, Y. Yu, Y. Lee, M. Osada, C. Murthy, S. Raghu, and H. Y. Hwang, Evolution of the superfluid density in infinite-layer nickelates, Phys. Rev. Lett. **137**, 196003 (2026).

[52] G. Chen, Y. Zhang, Z. Leng, G. Xi, W. Zhu, and J. Wu, Angle-resolved resistivity method for precise measurements of electronic nematicity, Phys. Rev. B **106**, 214519 (2022).

[53] J. Wu, A. T. Bollinger, X. He, and I. Božović, Detecting electronic nematicity by the angle-resolved transverse resistivity measurements, J. Supercond. Nov. Magn. **32**, 1623 (2019).

[54] L. Bauriedl et al., Supercurrent diode effect and magnetochiral anisotropy in few-layer $NbSe_2$, Nat. Commun. **13**, 4266 (2022).

[55] R. Wakatsuki and N. Nagaosa, Nonreciprocal current in noncentrosymmetric Rashba superconductors, Phys. Rev. Lett. **121**, 026601 (2018).

[56] J. Bardeen, Critical fields and currents in superconductors, Rev. Mod. Phys. **34**, 667 (1962).

[57] M. N. Kunchur, Evaluating superconductors through current-induced depairing, Condens. Matter **4**, 54 (2019).

[58] J. Romijn, T. M. Klapwijk, M. J. Renne, and J. E. Mooij, Critical pair-breaking current in superconducting aluminum strips far below Tc, Phys. Rev. B **26**, 3648 (1982).

[59] Y. Hou et al., Ubiquitous superconducting diode effect in superconductor thin films, Phys. Rev. Lett. **131**, 027001 (2023).

[60] D. Cerbu, V. N. Gladilin, J. Cuppens, J. Fritzsche, J. Tempere, J. T. Devreese, V. V. Moshchalkov, A. V. Silhanek, and J. Van de Vondel, Vortex ratchet induced by controlled edge roughness, New J. Phys. **15**, 063022 (2013).

[61] G. Blatter, M. V. Feigel'man, V. B. Geshkenbein, A. I. Larkin, and V. M. Vinokur, Vortices in high-temperature superconductors, Rev. Mod. Phys. **66**, 1125 (1994).

[62] J. Van de Vondel, C. C. de Souza Silva, B. Y. Zhu, M. Morelle, and V. V. Moshchalkov, Vortex-rectification effects in films with periodic asymmetric pinning, Phys. Rev. Lett. **94**, 057003 (2005).

[63] C. C. de Souza Silva, J. Van de Vondel, M. Morelle, and V. V. Moshchalkov, Controlled multiple reversals of a ratchet effect, Nature **440**, 651 (2006).

[64] W. Gillijns, A. V. Silhanek, V. V. Moshchalkov, C. J. O. Reichhardt, and C. Reichhardt, Origin of reversed vortex ratchet motion, Phys. Rev. Lett. **99**, 247002 (2007).

[65] D. R. Nelson and J. M. Kosterlitz, Universal jump in the superfluid density of two-dimensional superfluids, Phys. Rev. Lett. **39**, 1201 (1977).

[66] B. I. Halperin and D. R. Nelson, Resistive transition in superconducting films, J. Low Temp. Phys. **36**, 599 (1979).